\documentclass[aps,pre,reprint,letterpaper,amsmath,amssymb,superscriptaddress]{revtex4-2}

\usepackage{graphicx}
\usepackage{tikz}
\usepackage{booktabs}
\usepackage{xcolor}
\usepackage{csquotes}

\usepackage[final]{changes}

\definechangesauthor[name={Hsin-Yao}, color=blue]{HY}
\definechangesauthor[name={Dr.Ma}, color=red]{MA}

\begin{document}

\title{Delay kinetics of the Ehrenfest urn with first-in-first-out memory}

\author{Hsin-Yao Feng}
\affiliation{Graduate Institute of Applied Physics, National Chengchi University, Taipei, Taiwan}
\affiliation{Institute of Molecular Biology, Academia Sinica, Taipei, Taiwan}

\author{Yu-Chun Li}
\affiliation{Graduate Institute of Applied Physics, National Chengchi University, Taipei, Taiwan}
\affiliation{Affiliated Senior High School of National Taiwan Normal University, Taipei, Taiwan}

\author{Shih-Chieh Wang}
\affiliation{Department of Physics, National Dong Hwa University, Hualien, Taiwan}

\author{Wen-Jong Ma}
\email{mwj@nccu.edu.tw}
\affiliation{Graduate Institute of Applied Physics, National Chengchi University, Taipei, Taiwan}

\date{\today}

\begin{abstract}
We give the Ehrenfest urn a sharply bounded, order-preserving memory by letting the feedback act on the composition $m_t$ of a first-in-first-out (FIFO) buffer of $L$ bits, whose earliest bit is released deterministically at each step. A single delay kernel then governs both signs of the feedback, the sign fixing only the multiplicity of its marginal mode. Under negative feedback the mode is simple. Monotonic relaxation becomes a damped ring down with decay time, and the steady state spectrum acquires comb zeros at $\omega=2\pi k/L$. Under positive feedback the mode is double, which reduces the instability of the memoryless urn to marginal stability, and each stored fluctuation acts twice and doubles the effective diffusion to $2m(1-m)/L^{2}$. Escape becomes diffusive, with mean time $L^{2}/2$ times the binary Shannon entropy of the initial composition and the parameter-free first passage law of Kimura's \enquote{neutral genetic drift}. The order in which a finite memory is stored is, by itself, a source of nontrivial kinetics.
\end{abstract}

\maketitle

\begin{figure*}[t]
  \centering
  \begin{tikzpicture}
    \node[inner sep=0] (img) {\includegraphics[width=0.55\linewidth]{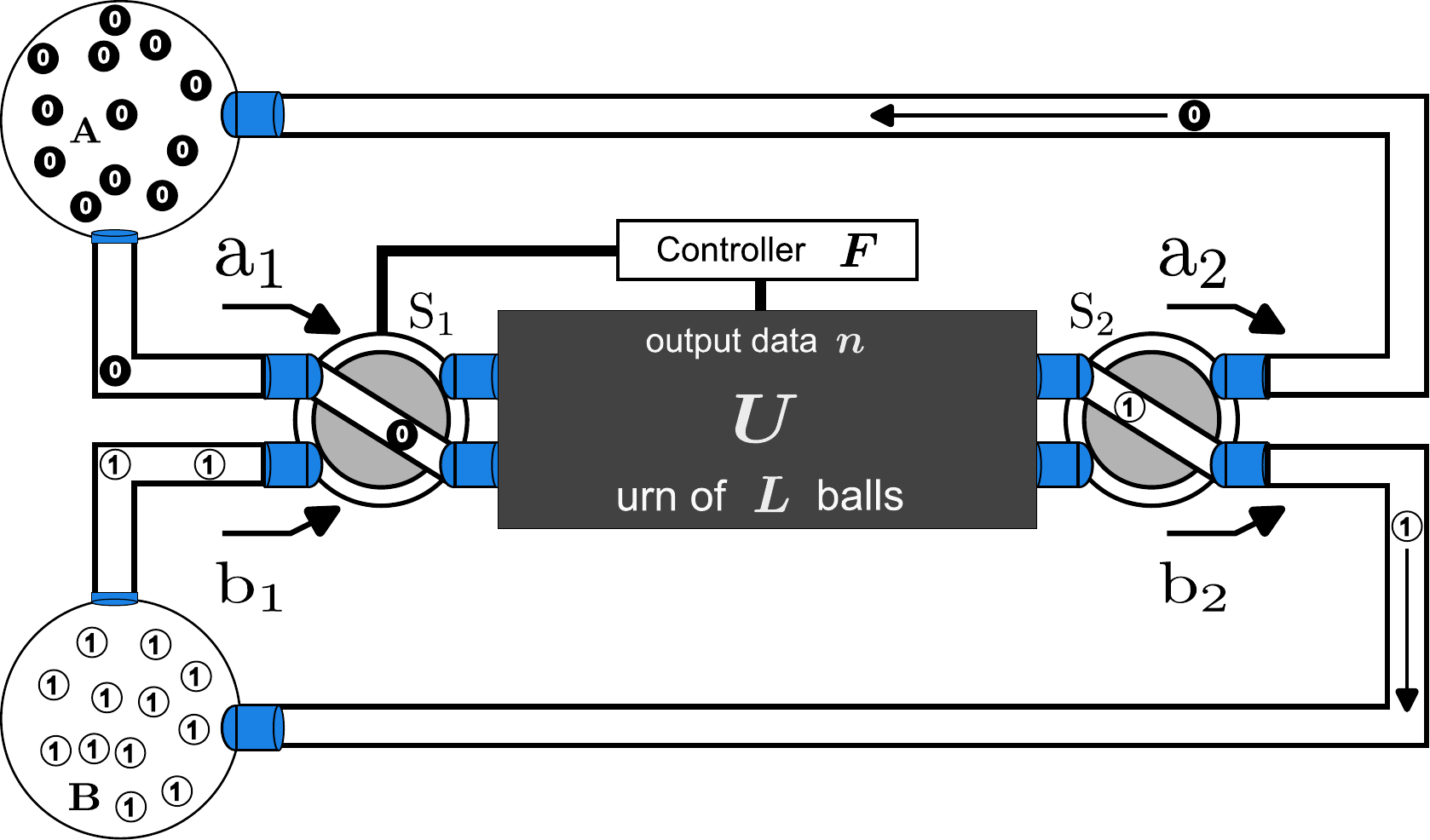}};
    \node[anchor=north west,overlay] at ([xshift=-6mm,yshift=1mm]img.north west) {(a)};
  \end{tikzpicture}

  \vspace{3mm}

  \begin{tikzpicture}
    \node[inner sep=0] (img) {\includegraphics[width=0.42\linewidth]{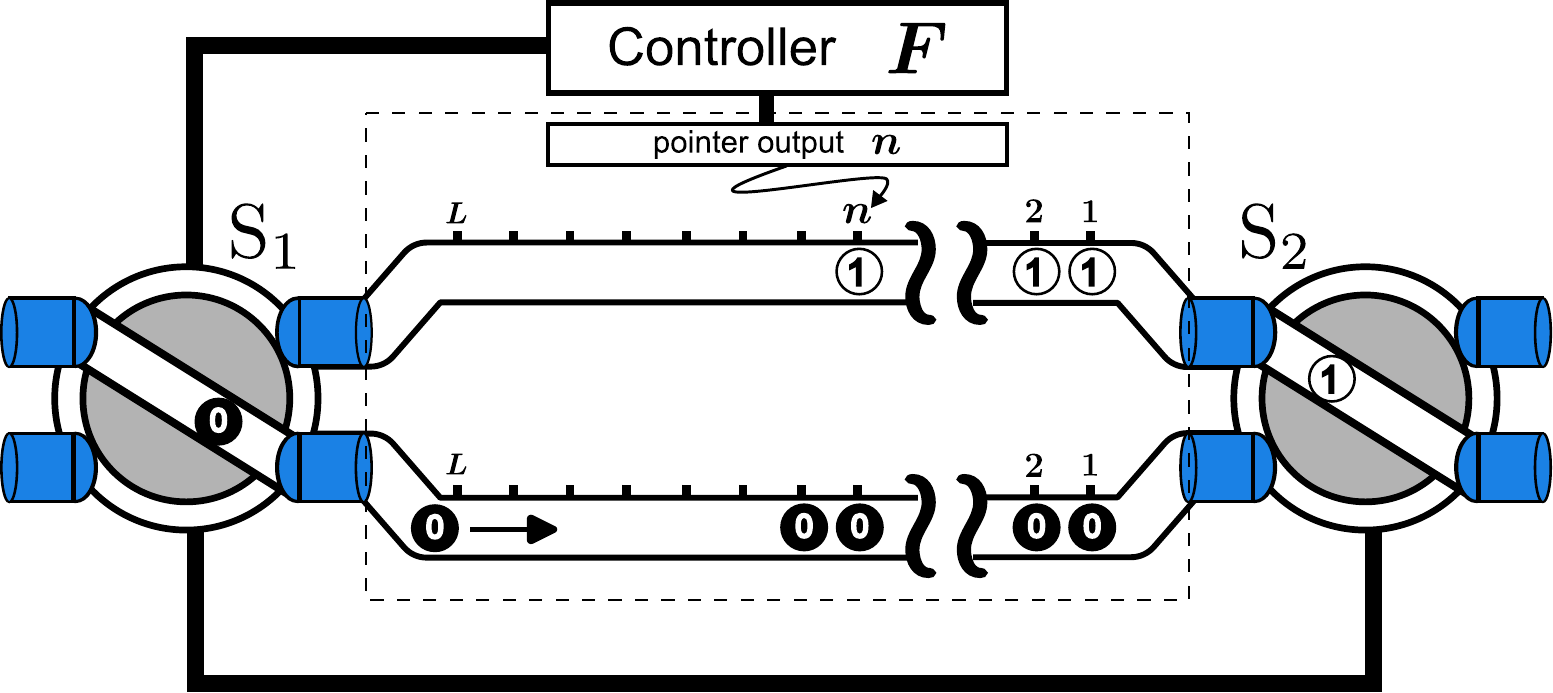}};
    \node[anchor=north west] at ([xshift=1mm,yshift=0mm]img.north west) {(b)};
  \end{tikzpicture}%
  \hspace{4mm}%
  \raisebox{4.5mm}{%
    \begin{tikzpicture}
      \node[inner sep=0] (img) {\includegraphics[width=0.42\linewidth]{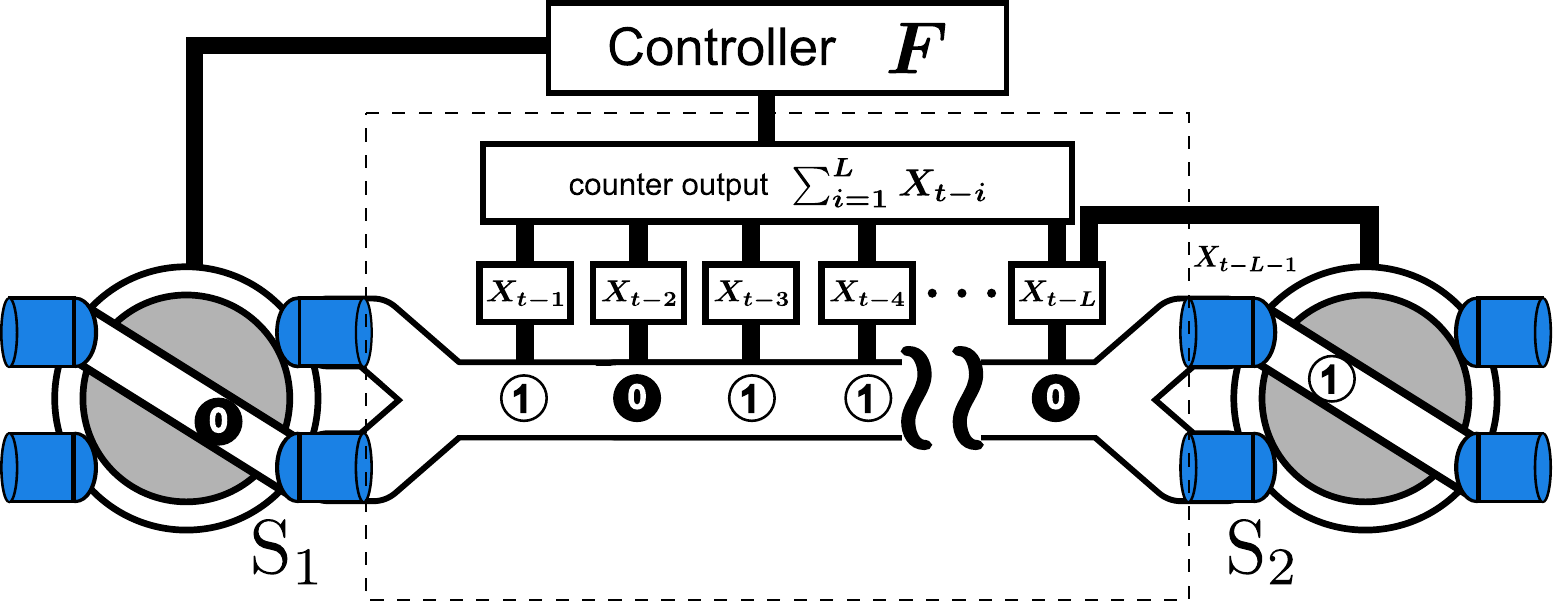}};
      \node[anchor=north west] at ([xshift=1mm,yshift=0mm]img.north west) {(c)};
    \end{tikzpicture}}
  \caption{Schematic plots of urns. (a) An urn as a storing facility connected to two tanks of type-specified balls, allowed to take a ball and to release another in each step. One of the four combined movement, $\mathrm{a}_1$ and $\mathrm{a}_2$, $\mathrm{a}_1$ and $\mathrm{b}_2$, $\mathrm{b}_1$ and $\mathrm{a}_2$, or, $\mathrm{b}_1$ and $\mathrm{b}_2$, (abbr. as $\mathrm{a}_1+\mathrm{a}_2$, $\mathrm{a}_1+\mathrm{b}_2$, $\mathrm{b}_1+\mathrm{a}_2$ and $\mathrm{b}_1+\mathrm{b}_2$, respectively) is carried out by controlling the pair of 
    switches $S_1$ and $S_2$.
 (b) Order-agnostic urn, keeping balls of different types stored in separated pipelines inside. (c) Order-dominated urn, arranging the balls stored by their entrance sequential order in one single pipeline inside. 
}
  \label{fig:urn_schematic}
\end{figure*}

\emph{Introduction.} The Ehrenfest urn~\cite{Ehrenfest1907}, in which a randomly chosen ball is moved to the other of two urns at each step, is a foundational model of stochastic relaxation and first passage in finite systems. Its dynamics are Markovian in the instantaneous composition, and the standard form relaxes to equilibrium~\cite{Kac1947} while the reverse form drives escape~\cite{Huillet2009,Flajolet2008} from specific initial to one of the two absorbing state. In many systems, however, feedback acts on recent history rather than on the present state alone, as in transcriptional delays~\cite{Lewis2003,Monk2003}, evidence accumulation in decision making~\cite{Ratcliff1978,Gold2007}, and social dynamics~\cite{Castellano2009,Singh2022}. Most memory models are unbounded or continuously decaying~\cite{Schutz2004,Bercu2018,Gut2021,Mori1965,Kubo1966,Burov2008,Metzler2000}, and a full history walk has been analyzed with an absorbing boundary~\cite{Keshet2005}. The sharply bounded, order-preserving alternative, a rolling window over the last $L$ events, smooths a signal into a Brownian-like one~\cite{Ma2013} and describes feedback with finite signal transmission~\cite{Loos2019,Rosinberg2017}. It has been studied for its stationary statistics, as the binary $N$-step Markov chain of Usatenko and Yampol'skii~\cite{Usatenko2003}, whose persistence parameter in $(-\tfrac12,\tfrac12)$ produces long-range correlations extending beyond the memory length, and as the finite memory elephant random walk of Ben-Ari \emph{et al.}~\cite{Ben-Ari2021}.  What remains open is the kinetics rather than the stationary statistics, and the question is sharpest at the two ends of the persistence range. At full positive feedback the uniform states become absorbing and the stationary theory no longer applies; at full negative feedback the slowest mode of the memory is complex and relaxation is oscillatory. To our knowledge, neither the relaxation nor the first passage problem has been solved at these ends.

Here we treat both ends as one object, an Ehrenfest urn whose feedback acts on a FIFO buffer, and show that a single delay kernel governs them. Negative feedback turns monotonic relaxation into a ring down with a fixed ratio of period to decay time. Positive feedback turns exponential escape into diffusive escape, whose mean time is $L^2/2$ times the entropy of the initial composition and whose statistics follow Kimura's law of \enquote{neutral genetic drift}~\cite{Kimura1955}. Under positive feedback the FIFO urn is a Moran process~\cite{nowak2006} in which the oldest individual dies, and the interior of the persistence range is the same process in which a newborn may switch type.

\emph{Model.} An urn holds $L$ bits; at each step one bit enters and one leaves (Fig.~\ref{fig:urn_schematic}). The incoming bit $X_t\in\{0,1\}$ is drawn with
\begin{equation}
    P(X_t=1)=f_s(m_t)\equiv\tfrac12\bigl[1+s\,(2m_t-1)\bigr],
    \label{eq:feedback}
\end{equation}
where $m_t$ is the fraction of 1s in the urn, initially $m_0$ with the bits in random order, and $s=-1$ (negative feedback) or $s=+1$ (positive feedback).  Releasing a bit of the type opposite to the one inserted gives the Ehrenfest urn and its reverse [Fig.~\ref{fig:urn_schematic}(b)], the Mabinogion urn~\cite{Flajolet2008}. In both, the number of 1s changes by $2X_t-1=\pm1$ at every step, and the dynamics are Markovian in $m_t$ with drift $s(2/L)(m_t-\tfrac12)$ and mean square step $1/L^2$. Relaxation takes the time $L/2$ for $s=-1$, while escape from $m_0=1/2$ takes the scale $L\ln L$ for $s=+1$~\cite{Huillet2009,Flajolet2008}. Releasing a uniformly chosen bit gives, at $s=+1$, the Moran process, with zero drift and single step variance $2m(1-m)/L^2$. Releasing the earliest bit gives the FIFO urn [Fig.~\ref{fig:urn_schematic}(c)], the subject of this Letter. Here $m_t=L^{-1}\sum_{j=1}^{L}X_{t-j}$ is the moving average of the input and
\begin{equation}
    m_{t+1}-m_t=\frac{X_t-X_{t-L}}{L}.
    \label{eq:FIFO_update}
\end{equation}
A step may now leave the composition unchanged, and the state is the full ordered buffer, not $m_t$ alone. Writing $X_t=f_s(m_t)+\xi_t$, the fluctuation $\xi_t$ has zero mean given the past, so it is uncorrelated in time, with variance $\sigma_\xi^2(m)=m(1-m)$. Equation~\eqref{eq:FIFO_update} becomes
\begin{equation}
    m_{t+1}-m_t=\frac{s}{L}\,(m_t-m_{t-L})+\frac{1}{L}\,(\xi_t-\xi_{t-L}).
    \label{eq:evol_main}
\end{equation}

\emph{Unifying kernel.} In continuous time, Eq.~\eqref{eq:evol_main} becomes the stochastic delay equation
\begin{equation}
    \dot m(t)-\frac{s}{L}\bigl[m(t)-m(t-L)\bigr]=\eta(t),
    \label{eq:dde_main}
\end{equation}

with colored noise $\eta(t)=L^{-1}[\xi(t)-\xi(t-L)]$. The deterministic kernel admits solutions $\propto e^{kt}$ with
\begin{equation}
    \chi_s(u)\equiv u-s\bigl(1-e^{-u}\bigr)=0,\qquad u\equiv kL.
    \label{eq:char_unified}
\end{equation}
Since $\chi_s'(u)=1-se^{-u}$ and $\chi_s''(u)=se^{-u}$, the only real root is $u=0$, which is simple under negative feedback [$\chi_-'(0)=2$], where $\chi_-$ is monotonic, and double under positive feedback [$\chi_+'(0)=0$, $\chi_+''(0)=1$], where $\chi_+$ is strictly convex. Writing $u=\alpha+i\beta$, the imaginary part of Eq.~\eqref{eq:char_unified} gives $e^{-\alpha}=\beta/(s\sin\beta)$, which confines the complex roots to the bands $\beta\in(\pi,2\pi),(3\pi,4\pi),\ldots$ for $s=-1$ and $(2\pi,3\pi),(4\pi,5\pi),\ldots$ for $s=+1$, all strictly in the left half plane~\cite{hayes1950}; in closed form $u=s+W_k(-se^{-s})$ with $W_k$ the Lambert function, the slowest complex pair being the branch $k=1$ and its conjugate (Sec.~\ref{sec:neg_mean}). The long-time behavior is therefore dictated by the marginal root $u=0$, and its multiplicity, set by $\chi_s'(0)=1-s$, is the only structural difference between the two signs.

\begin{figure}[tb]
    \centering
    \includegraphics[width=\columnwidth]{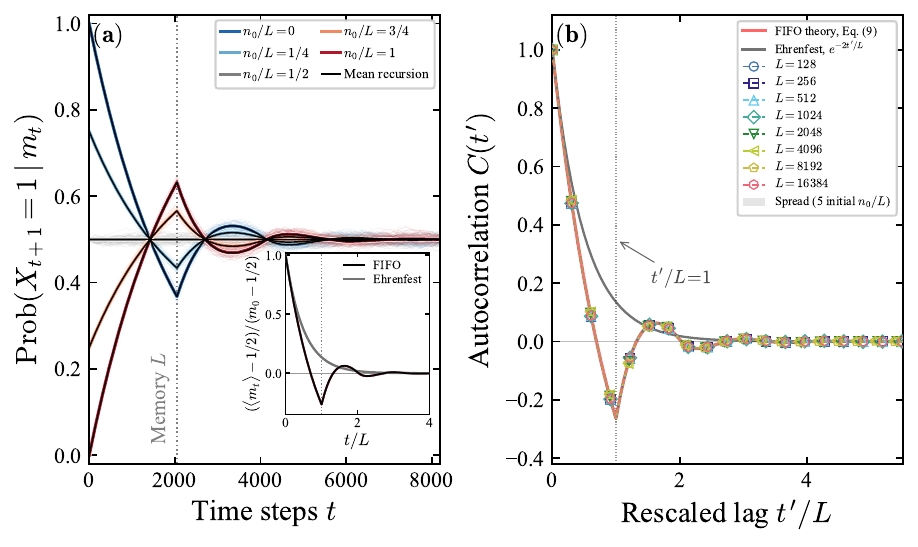}
    \caption{Negative feedback. (a) $m_t$ for $L=2048$ from five initial compositions $m_0\in\{0,1/4,1/2,3/4,1\}$, showing 50 trajectories (faint), ensemble means over 2000 realizations (bold), and the mean recursion of Eqs.~\eqref{eq:neg_transient_main} and~\eqref{eq:neg_delay} (black). Inset: the normalized mean offset $(\langle m_t\rangle-\tfrac12)/(m_0-\tfrac12)$, onto which all $m_0$ collapse (FIFO, black), against the Ehrenfest urn, $(1-2/L)^t$ (grey). (b) Steady state autocorrelation $C(t')$ vs $t'/L$ for $L=2^7$--$2^{14}$ (markers, with bands spanning the five initial compositions), compared with the inverse Fourier transform of Eq.~\eqref{eq:theoretical_psd} (red) and the Ehrenfest autocorrelation $e^{-2t'/L}$ (grey). }
    \label{fig:negative_feedback}
\end{figure}

\emph{Negative feedback.} With $s=-1$ the feedback is linear, so the mean offset $\mu_t\equiv\langle m_t\rangle-1/2$ obeys a closed recursion (Sec.~\ref{sec:neg_mean}). While the initial bits are being flushed, $0\le t\le L$, a randomly ordered initial buffer gives
\begin{equation}
    \mu_t=\bigl(\tfrac12-m_0\bigr)\bigl[1-2(1-1/L)^{t}\bigr],
    \label{eq:neg_transient_main}
\end{equation}
so the mean crosses $1/2$ at $t\simeq L\ln2$ and reaches $\mu_L\to(1-2/e)(\tfrac12-m_0)$, an overshoot of $26\%$ of its initial offset before the first fed-back bits are released, the kink at $t=L$ in Fig.~\ref{fig:negative_feedback}(a). For $t\ge L$ every bit in the buffer was drawn by the rule, so $m_t=L^{-1}\sum_j X_{t-j}$ with $\langle X_j\rangle=\tfrac12-\mu_j$ gives the constraint
\begin{equation}
    Q_-\equiv\mu_t+\frac{1}{L}\sum_{j=t-L}^{t-1}\mu_j=0
    \qquad(t\ge L),
    \label{eq:Q_minus}
\end{equation}
which the recursion $\mu_{t+1}-\mu_t=-L^{-1}(\mu_t-\mu_{t-L})$ conserves. The general solution $\mu_t=A_0+\sum_kA_ke^{u_kt/L}$ contains the constant mode of the simple root; as $t\to\infty$ the decaying modes drop out of the window and $Q_-\to2A_0$, so $A_0=0$ and the mean relaxes to $1/2$ from any start. The approach is a ring down rather than a monotonic decay, because the urn corrects its state with information that is $L$ steps old and the stored history acts as inertia. Its rate is set by the slowest complex root of $\chi_-$, $u_1=W_1(e)-1$, i.e., $\alpha_1\approx-1.532$ and $\beta_1\approx4.597$, so $\mu(t)\sim e^{-|\alpha_1|t/L}\cos(\beta_1t/L+\psi)$ with
\begin{equation}
    \tau_{\mathrm{decay}}=\frac{L}{|\alpha_1|}\approx0.653\,L,\qquad
    T_{\mathrm{osc}}=\frac{2\pi L}{\beta_1}\approx1.367\,L,
    \label{eq:neg_timescales}
\end{equation}
in place of the monotonic decay on $L/2$ of the memoryless urn. Their ratio, $T_{\mathrm{osc}}/\tau_{\mathrm{decay}}\approx2.09$, is fixed by the kernel alone. At finite $L$ the discrete recursion adds $u^2/(2L)$ to $\chi_-$, which moves the measured decay time toward $0.653\,L$ from above as $L$ grows.

Fourier transforming Eq.~\eqref{eq:dde_main} at $s=-1$ gives the steady state spectrum (Sec.~\ref{sec:supp_psd})
\begin{equation}
    S_m(\omega)=\frac{\sigma_\xi^2}{L^2}\,
    \frac{|1-e^{-i\omega L}|^2}{|i\omega+L^{-1}(1-e^{-i\omega L})|^2},
    \label{eq:theoretical_psd}
\end{equation}
with $\sigma_\xi^2\to1/4$ at the fixed point, an $O(1/L)$ approximation since $\sigma_\xi^2=\tfrac14-\delta m^2$ with $\delta m\equiv m-\tfrac12$ and $|\delta m|\sim L^{-1/2}$ in the steady state. Its comb zeros at $\omega=2\pi k/L$ ($k\neq0$) mark perturbations cancelled by their own delayed release, and for $\omega L\gg1$
\begin{equation}
    S_m(\omega)\to\sigma_\xi^2\Bigl[\frac{\sin(\omega L/2)}{\omega L/2}\Bigr]^2
    \propto(\omega L)^{-2},
    \label{eq:psd_tail_main}
\end{equation}
the envelope of a length-$L$ moving average. The inverse transform of Eq.~\eqref{eq:theoretical_psd} is the autocorrelation onto which simulations for $L=2^7$--$2^{14}$ collapse against $t'/L$ [Fig.~\ref{fig:negative_feedback}(b)]; the negative rebound near $t'/L=1$ is the signature of the overshoot.

\begin{figure}[tb]
    \centering
    \includegraphics[width=\columnwidth]{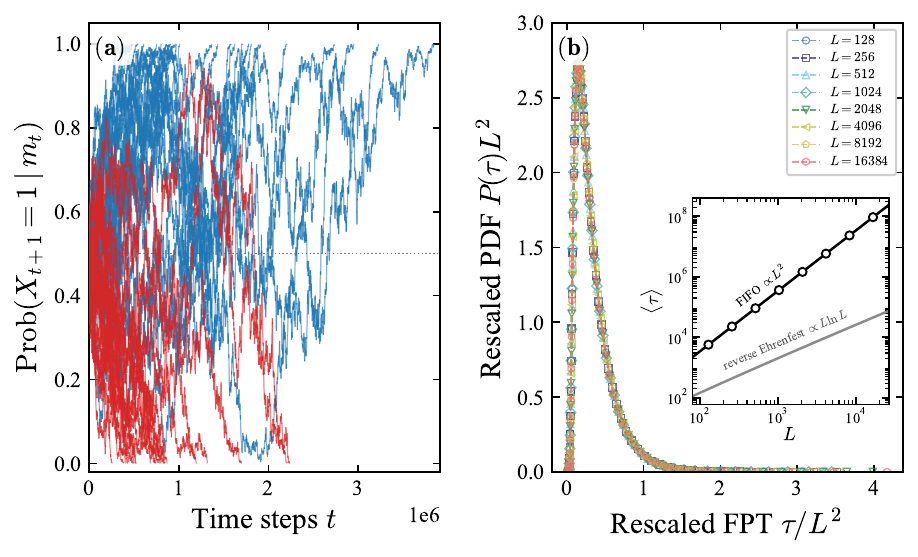}
    \caption{Positive feedback. (a) Fifty trajectories of $m_t$ for $L=2048$ from $m_0=1/2$ randomly placed ones, run to absorption at $m=1$ (blue) or $m=0$ (red); dotted line at $m=1/2$. (b) First passage distributions for $L=2^7$--$2^{14}$ ($10^6$ realizations per $L$), collapsed as $P(\tau)L^2$ vs $\tau/L^2$. Inset: $\langle\tau\rangle$ vs $L$ for the FIFO urn (markers; error bars smaller than the markers) against $\tfrac12L^2\ln2$ of Eq.~\eqref{eq:closed_tau} (black line), and the mean absorption time of the reverse Ehrenfest urn from $m_0=1/2$ (grey line), obtained from its birth--death equations (Sec.~\ref{sec:simulation}), which grows only as $L\ln L$. }
    \label{fig:positive_feedback}
\end{figure}

\begin{figure*}[tb]
    \centering
    \includegraphics[width=\textwidth]{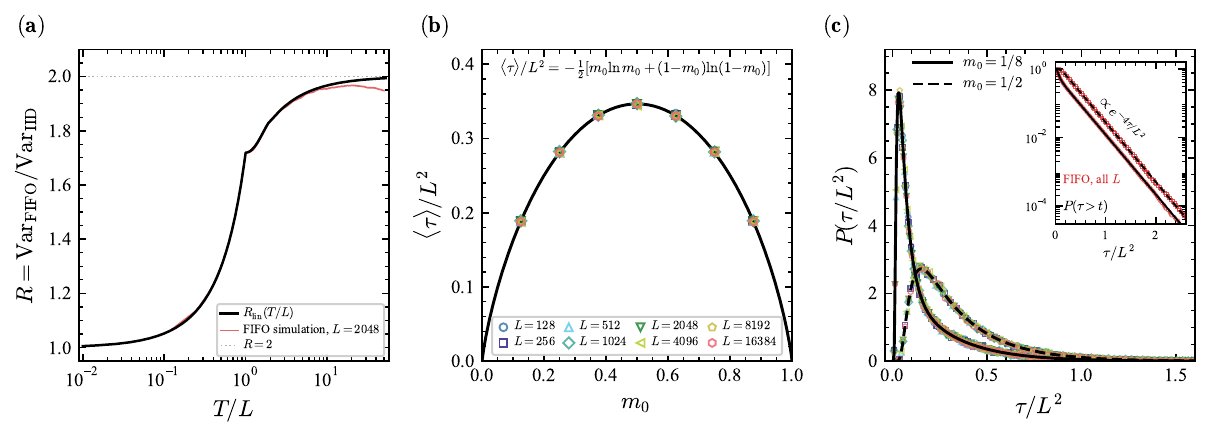}
    \caption{Parameter-free tests of the FIFO theory for $L=2^7$--$2^{14}$. (a) Variance ratio $R=\mathrm{Var}_{\mathrm{FIFO}}/\mathrm{Var}_{\mathrm{IID}}$ of the displacement $m(T)-m(0)$, against the uncorrelated walk at $D_{\mathrm{inst}}$, vs $T/L$ at $L=2048$, from simulation (red) and from the linearized prediction $R_{\mathrm{lin}}$ of Eq.~\eqref{eq:WK_main} (black); dotted line at $R=2$. (b) Mean absorption time $\langle\tau\rangle/L^{2}$ vs $m_0$ for all eight $L$ ($10^{5}$ events per point) against the entropy form of Eq.~\eqref{eq:closed_tau} (black). (c) Densities of the absorption time vs $\tau/L^{2}$ for $m_0=1/8$ and $1/2$ (markers as in (b)); the lines are the density $-\,dP(\tau>t)/dt$ of the Kimura law, Eq.~\eqref{eq:kimura_survival}. Inset: pooled survival function $P(\tau>t)$, with tail $\propto e^{-4\tau/L^{2}}$.}
    \label{fig:wald_universality}
\end{figure*}

\emph{Positive feedback.} With $s=+1$ the marginal root is double and Eq.~\eqref{eq:char_unified} has no growing mode, so the exponential instability of the memoryless urn is critically slowed to marginal stability and its noise dominated escape on the scale $L\ln L$ [Fig.~\ref{fig:positive_feedback}(b), inset] gives way to the smooth arcs of Fig.~\ref{fig:positive_feedback}(a). A double root alone would give an $\omega^{-4}$ pole in the response, i.e., superdiffusion with $\mathrm{Var}\propto t^3$. Conservation removes it. Every inserted bit is eventually released unchanged, so the integrated noise telescopes, $\int_0^T\eta\,dt=L^{-1}\bigl[\int_{T-L}^{T}\xi\,ds-\int_{-L}^{0}\xi\,ds\bigr]$, with variance $2\sigma_\xi^2/L$ bounded for all $T\ge L$. In frequency space $|\tilde\eta(\omega)|^2\to\sigma_\xi^2\omega^2$, and the spectrum reduces to the diffusive form $S_m\to4\sigma_\xi^2/(L\omega)^2$.

Conditioning on the compositions but not on the order of the stored bits, so that the released bit is a Bernoulli($m_{t-L}$) draw,
\begin{equation}
\begin{split}
    \mathbb{E}[\Delta m\mid m_t,m_{t-L}]&=\frac{m_t-m_{t-L}}{L},\\
    \mathrm{Var}[\Delta m\mid m_t,m_{t-L}]&=\frac{m_t(1-m_t)+m_{t-L}(1-m_{t-L})}{L^2}.
\end{split}
\label{eq:drift_var_main}
\end{equation}
The drift is non-Markovian, but $m$ evolves on the scale $L^2$, parametrically slower than the delay $L$, so the closure $m_{t-L}\approx m_t\equiv m$ holds to $O(1/L)$ and gives $D_{\mathrm{inst}}(m)\equiv\tfrac12\mathrm{Var}=m(1-m)/L^2$, the Moran value for $N=L$ individuals, confirmed by binned single step variances (Sec.~\ref{subsec:diffusion}). An uncorrelated walk at this $D_{\mathrm{inst}}$ has $S_m=2D_{\mathrm{inst}}/\omega^2=2\sigma_\xi^2/(L\omega)^2$, half the FIFO value. The missing half is a correlation invisible in a single step. With $\langle\xi_a\xi_b\rangle=\sigma_\xi^2\delta_{ab}$,
\begin{equation}
    \langle\eta(t)\,\eta(t+\Delta)\rangle
    =\frac{\sigma_\xi^2}{L^2}\bigl[2\delta_{\Delta,0}
    -\delta_{\Delta,L}-\delta_{\Delta,-L}\bigr],
    \label{eq:eta_autocorr_main}
\end{equation}
since the same draw enters the increment sequence on entry and again, with opposite sign, on release $L$ steps later. Replayed through the feedback, each stored fluctuation acts twice. Quantitatively, the accumulated variance
\begin{equation}
    \mathrm{Var}[m(T)-m(0)]
    =\frac{2}{\pi}\int_0^\infty S_m(\omega)\,[1-\cos\omega T]\,d\omega
    \label{eq:WK_main}
\end{equation}
weights $\omega\sim1/T$, so its long-time ratio to the uncorrelated walk is the ratio of the $\omega\to0$ coefficients, $R_{\mathrm{lin}}\to4\sigma_\xi^2/2\sigma_\xi^2=2$, while the higher frequency content of the FIFO spectrum holds $R_{\mathrm{lin}}<2$ at finite $T/L$ [Fig.~\ref{fig:wald_universality}(a); Sec.~\ref{sec:escape}]. The diffusion governing escape is therefore
\begin{equation}
    D_{\mathrm{eff}}(m)=2D_{\mathrm{inst}}(m)=\frac{2m(1-m)}{L^2}.
    \label{eq:D_eff}
\end{equation}

\emph{Escape time and the Kimura law. } With Eq.~\eqref{eq:D_eff}, the mean first passage equation $D_{\mathrm{eff}}(m)T_1''(m)=-1$ with absorbing boundaries~\cite{Redner2001,Risken1996} gives
\begin{equation}
\begin{split}
    T_1(m_0)&=-\tfrac{L^2}{2}\bigl[m_0\ln m_0+(1-m_0)\ln(1-m_0)\bigr],\\
    \langle\tau\rangle&=T_1(\tfrac12)=\tfrac12L^2\ln2\approx0.347\,L^2,
\end{split}
\label{eq:closed_tau}
\end{equation}
the Shannon entropy of the initial composition in units of $L^2/2$, the form found by Kimura and Ohta for \enquote{neutral Wright--Fisher drift}~\cite{Kimura1969} with a different prefactor. Direct simulation reproduces $T_1$ for $m_0\in[1/8,7/8]$ and $L=2^7$--$2^{14}$, with a mean deviation below $0.5\%$ at every $L$ [Fig.~\ref{fig:wald_universality}(b); Sec.~\ref{sec:escape}]. At $m_0=1/2$ the deviation falls from $0.66\%$ at $L=128$ to $\lesssim0.1\%$ for $L\ge1024$, consistent with an additive $O(L)$ correction (Table~\ref{tab:tau_extended}). A continuum walk driven by the undoubled $D_{\mathrm{inst}}$ escapes in $L^2\ln2=0.693\,L^2$; the measured ratio of the two escape times, $0.504\pm0.002$ (Table~\ref{tab:three_way}), is the doubling of Eq.~\eqref{eq:D_eff} carried through to the first passage time. The closure behind Eq.~\eqref{eq:closed_tau} requires the displacement over one memory span, $\sqrt{2D_{\mathrm{eff}}L}=2\sqrt{m(1-m)/L}$, to be small against the distance to the nearer boundary, $L\min(m,1-m)\gg4$, which confines corrections to $O(1)$ sites of a boundary.

The boundary reached follows from the conserved mean. Because the feedback is linear, $M_t\equiv\langle m_t\rangle$ obeys $M_{t+1}=(1+1/L)M_t-M_{t-L}/L$ for $t\ge L$, with $m_0$ in place of $M_{t-L}$ while a randomly ordered initial buffer is flushed; $M_t=m_0$ solves both branches, and absorbed trajectories obey the same dynamics, so $\langle m_t\rangle=m_0$ at every $t$ and $L$. Since every trajectory ends at $0$ or $1$, the splitting probability is $\pi_1(m_0)=m_0$, in place of the exponentially small reversal probability of the memoryless urn.

Zero drift with $D\propto m(1-m)$ and two absorbing boundaries is the \enquote{neutral genetic drift} problem solved by Kimura~\cite{Kimura1955}. The survival probability of the absorption time therefore carries no free parameter,
\begin{equation}
    P(\tau>t)=\sum_{j\ge0}\bigl[P_{2j}(r)-P_{2j+2}(r)\bigr]\,
    e^{-(2j+1)(2j+2)\,2t/L^{2}},
    \label{eq:kimura_survival}
\end{equation}
with $r=1-2m_0$ and $P_n$ the Legendre polynomials; its integral over $t$ reproduces Eq.~\eqref{eq:closed_tau}, and its negative derivative is the first passage density. The densities for all $L$ collapse under $\tau/L^{2}$, the fitted exponent of $\langle\tau\rangle$ being $\zeta=1.999\pm0.0003$ [Fig.~\ref{fig:positive_feedback}(b)], and fall on that of Eq.~\eqref{eq:kimura_survival} for symmetric and asymmetric starts alike [Fig.~\ref{fig:wald_universality}(c)]. The $j=0$ mode is the uniform density, an eigenfunction of $\partial_m^2[D_{\mathrm{eff}}P]$ because $D_{\mathrm{eff}}''=-4/L^2$. The surviving ensemble flattens onto it for $t\gtrsim0.2L^2$ and thereafter shrinks by the factor $e^{-0.8}\approx0.45$ per $0.2L^2$ [Fig.~\ref{fig:D_of_m_verification}(b)], the pure exponential tail $P(\tau>t)\simeq6m_0(1-m_0)\,e^{-4t/L^{2}}$ at a rate independent of the start; the undoubled $D_{\mathrm{inst}}$ would give $e^{-0.4}=0.67$.

\emph{Conclusion.} We changed one rule of the Ehrenfest urn, which bit leaves: the earliest, instead of a random one or one of the opposite type. Relaxation and escape both changed, and one delay kernel, Eq.~\eqref{eq:char_unified}, accounts for both. Under negative feedback the stored history acts as inertia. The mean overshoots one half by $(1-2/e)(\tfrac12-m_0)$, a fixed $26\%$ of its initial offset, and then rings down with a ratio of period to decay time of $2.09$. Under positive feedback the same delay removes the instability of the memoryless urn and replaces exponential escape by diffusion. The diffusion coefficient is twice the single step value, $D_{\mathrm{eff}}=2D_{\mathrm{inst}}$ [Eq.~\eqref{eq:D_eff}], because every inserted bit acts on the composition twice, once when it enters and again $L$ steps later when it is released [Eq.~\eqref{eq:eta_autocorr_main}]. The mean escape time is $L^2/2$ times the entropy of the initial composition, and the distribution of escape times is Kimura's [Eq.~\eqref{eq:kimura_survival}].

Read as a population, the positive feedback urn holds $L$ individuals; each newborn copies the type of a randomly chosen member, and the oldest member dies. This is a Moran process~\cite{nowak2006} with death by age instead of death at random.  Moran and FIFO have the same birth rule and the same single step variance and differ only in who dies, yet the age-ordered population reaches fixation in half the mean time.  Age-structured populations with fixed lifespans have been characterized through an effective population size~\cite{Felsenstein1971,Hill1972278,Sagitov2005}; the FIFO urn is one such population, and the present results give its kinetics.

The two cases, $s=\pm1$, are the ends of the family of Eq.~\eqref{eq:feedback} with $s$ taken anywhere in $[-1,1]$. Its interior is the binary $N$-step Markov chain of Usatenko and Yampol'skii~\cite{Usatenko2003}, with persistence parameter $s/2$ and $N=L$, and the finite memory elephant random walk of Ref.~\cite{Ben-Ari2021}. In population terms it is the same population in which a newborn switches type with probability $(1-s)/2$, so that no type dies out for good and the composition has a stationary distribution~\cite{Wright1931} instead of fixing. Its kinetics, and how the ring down at $s=-1$ turns into diffusive escape as $s\to+1$, are the natural next step.

\emph{Acknowledgments.} Computations were performed at the Graduate Institute of Applied Physics, National Chengchi University.

\emph{Data availability.} The data and code that support the findings of this article are available from the authors upon reasonable request.

\bibliographystyle{apsrev4-2}
\bibliography{My_Library}

\onecolumngrid
\clearpage
\appendix

\begin{center}
    \textbf{\Large Supplemental Material for \\ Delay kinetics of the Ehrenfest urn with first-in-first-out memory}
\end{center}

\setcounter{equation}{0}
\setcounter{figure}{0}
\setcounter{table}{0}
\setcounter{page}{1}

\counterwithout{equation}{section}
\renewcommand{\theequation}{S\arabic{equation}}
\renewcommand{\thefigure}{S\arabic{figure}}
\renewcommand{\thetable}{S\arabic{table}}
\renewcommand{\thesection}{S\arabic{section}}

\section{Mean relaxation under negative feedback}
\label{sec:neg_mean}

Averaging the update $m_{t+1}-m_t=L^{-1}(X_t-X_{t-L})$ with $\langle X_t\rangle=1-\langle m_t\rangle$ closes because the feedback is linear. The released bit is an initial seed for $t<L$, with $\langle X_{t-L}\rangle=m_0$ for a random initial permutation, and a bit drawn by the rule for $t\ge L$, so that
\begin{equation}
    \langle m_{t+1}\rangle=\Bigl(1-\tfrac1L\Bigr)\langle m_t\rangle+
    \begin{cases}
        \dfrac{1-m_0}{L}, & 0\le t<L,\\[6pt]
        \dfrac{\langle m_{t-L}\rangle}{L}, & t\ge L.
    \end{cases}
\label{eq:neg_delay}
\end{equation}
Iterating the first branch from $\langle m_0\rangle=m_0$ gives Eq.~\eqref{eq:neg_transient_main} of the main text; iterating both reproduces $\langle m_t\rangle$ to within the statistical error of the ensemble means for the five initial compositions of Fig.~\ref{fig:negative_feedback}(a), and by linearity $[\langle m_t\rangle-1/2]/(m_0-1/2)$ collapses onto a single master curve.

The second branch is the discrete form of Eq.~\eqref{eq:dde_main} at $s=-1$. Its complex roots $u=W_{k}(e)-1$ sit in the bands $\beta\in(\pi,2\pi)\cup(3\pi,4\pi)\cup\cdots$ of the main text; the leading pair ($k=\pm1$) is $\alpha_1\approx-1.5321$, $\beta_1\approx4.5972$, and the next is $\alpha_2\approx-2.394$, $\beta_2\approx10.87$. A damped-cosine fit to $\langle m_t\rangle$ misestimates the decay rate ($\sim1.58$ instead of $1.532$) because the subleading mode, with $|\alpha_2|-|\alpha_1|\approx0.86$, overlaps it in the visible window; the relaxation is therefore tested by direct iteration of Eq.~\eqref{eq:neg_delay}, with the decay scale read from the eigenvalue. Inserting $\langle m_t\rangle-\tfrac12\propto e^{ut/L}$ into the second branch gives $Le^{u/L}-L+1=e^{-u}$, i.e., $\chi_-(u)+u^2/(2L)+O(L^{-2})=0$, the finite-$L$ correction quoted in the main text.

\section{Steady state spectrum under negative feedback}
\label{sec:supp_psd}

Equation~\eqref{eq:dde_main} at $s=-1$ is a stochastic delay differential equation~\cite{atay2010,Ando2017} driven by $\eta(t)=L^{-1}[\xi(t)-\xi(t-L)]$. In the linear noise approximation~\cite{Galla2009,Brett2013} the noise variance is evaluated at the fixed point, $\sigma_\xi^2\to\sigma_\xi^2(1/2)=1/4$; since $\sigma_\xi^2(m)=1/4-(m-1/2)^2$ and $|\delta m|\sim L^{-1/2}$ in the steady state, the error is $O(1/L)$. Fourier transforming with $\mathcal{F}[\dot f]=i\omega\tilde f$ and $\mathcal{F}[f(t-L)]=e^{-i\omega L}\tilde f$ gives $\widetilde{\delta m}=\tilde\eta/[i\omega+L^{-1}(1-e^{-i\omega L})]$ with $|\tilde\eta|^2=(\sigma_\xi^2/L^2)|1-e^{-i\omega L}|^2$, so that, with $|1-e^{-i\omega L}|^2=4\sin^2(\omega L/2)$,
\begin{equation}
    S_m(\omega)
    = \frac{\sigma_\xi^2}{L^2}\,\frac{4\sin^2(\omega L/2)}{[\omega + L^{-1}\sin(\omega L)]^2 + [L^{-1}(1 - \cos\omega L)]^2}.
\label{eq:full_psd}
\end{equation}
The numerator vanishes at $\omega=2\pi k/L$ for all integers $k\neq0$; these comb zeros encode the complete replacement of the buffer every $L$ steps. The autocorrelation $C(t')$ in Fig.~\ref{fig:negative_feedback}(b) is the numerical inverse Fourier transform of Eq.~\eqref{eq:full_psd}, normalized to $C(0)=1$.

\section{Diffusion under positive feedback}
\label{subsec:diffusion}

\begin{figure}[tb]
\centering
\includegraphics[width=\textwidth]{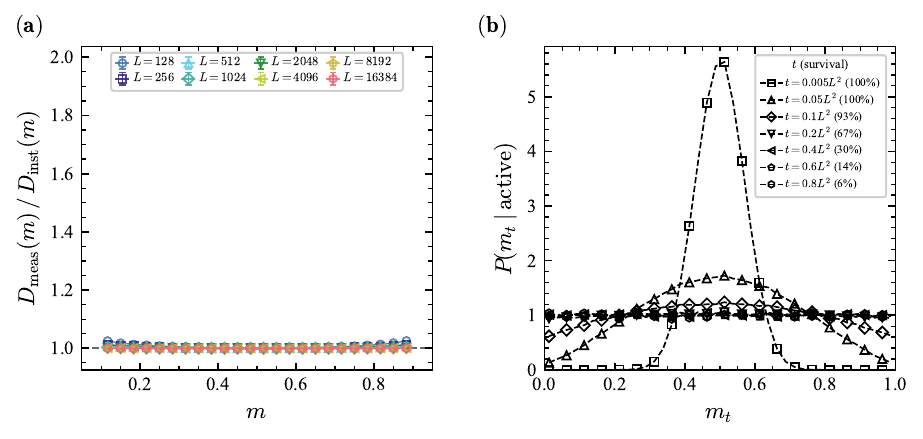}
\caption{Local diffusion and slowest eigenmode under positive feedback. (a) $D_{\mathrm{meas}}(m)/D_{\mathrm{inst}}(m)$ for $L=2^7$--$2^{14}$, with $D_{\mathrm{inst}}=m(1-m)/L^2$ from Eq.~\eqref{eq:D_state_dependent}. Each $L$ uses $5\times10^4$ escape trajectories; the first $L$ steps of each are discarded, and the rest are sorted into 30 bins of $m$. Only $0.1<m<0.9$ is shown. $D_{\mathrm{inst}}$ is averaged over the samples in each bin; error bars are standard errors over trajectories. The ratio departs from 1 most near $m=0.1$ and $0.9$, by $2.5\%$ at $L=128$ and by less than $1.3\%$ for $L\ge256$. (b) Distribution of $m_t$ among the trajectories still active at time $t$, for $L=2048$ and $10^6$ trajectories, as histograms with 40 bins at $t/L^2=0.005$, $0.05$, $0.1$, $0.2$, $0.4$, $0.6$, $0.8$. The legend gives the fraction still active. The distribution starts as a narrow Gaussian peak at $m=1/2$ and becomes flat. From $t=0.2L^2$ on, the active fraction drops by a factor of $0.45$ every $0.2L^2$, which is $e^{-0.8}$ for $\lambda=4/L^2$ [Eq.~\eqref{eq:QS_decay}].}
\label{fig:D_of_m_verification}
\end{figure}

Under the quasistationary closure $m_{t-L}\approx m_t\equiv m$ of the main text, the conditional variance of a single update gives
\begin{equation}
    \mathrm{Var}(\Delta m \mid m) = \frac{2m(1-m)}{L^2},
    \qquad
    D_{\mathrm{inst}}(m) \equiv \frac{\mathrm{Var}(\Delta m \mid m)}{2} = \frac{m(1-m)}{L^2},
    \label{eq:D_state_dependent}
\end{equation}
with the It\^o convention $D=\mathrm{Var}(dx)/(2dt)$; this is the diffusion of a Moran process with $N=L$ individuals. The binned estimator $D_{\mathrm{meas}}(m)\equiv\tfrac12\mathrm{Var}(\Delta m\mid m_t\in\mathrm{bin}\,m)$ follows $D_{\mathrm{inst}}$ on $0.1<m<0.9$ to within $2.5\%$ at $L=128$ and $1.3\%$ for $L\ge256$ [Fig.~\ref{fig:D_of_m_verification}(a)]; the bins outside this range, not shown, carry larger lattice corrections but negligible weight in the first passage integral.

The effective diffusion $D_{\mathrm{eff}}=2D_{\mathrm{inst}}$ of the main text has $D_{\mathrm{eff}}''=-4/L^2$, so the uniform density is an eigenfunction of $\partial_tP=\partial_m^2[D_{\mathrm{eff}}(m)P]$ with decay rate $\lambda=4/L^2$, the $j=0$ mode of Eq.~\eqref{eq:kimura_survival}. With the left eigenfunction $6m(1-m)$ the survival fraction obeys
\begin{equation}
    S(t)\;\simeq\;6m_0(1-m_0)\,e^{-4t/L^2}\;\overset{m_0=1/2}{=}\;\tfrac32\,e^{-4t/L^2}.
    \label{eq:QS_decay}
\end{equation}
Figure~\ref{fig:D_of_m_verification}(b) shows the surviving ensemble broadening from a Gaussian peak at $m=1/2$ to this uniform profile for $t\gtrsim0.2L^2$; the successive survival fractions $67\%$, $30\%$, $14\%$, $6\%$ in the legend match the predicted $67.4\%$, $30.3\%$, $13.6\%$, $6.1\%$.

\section{Escape statistics}
\label{sec:escape}

Repeating the Fourier solution of Sec.~\ref{sec:supp_psd} for $s=+1$ reverses the sign of the drift term,
\begin{equation}
    S_m^{\mathrm{FIFO}}(\omega) = \frac{\sigma_\xi^2(m)}{L^2}\,
    \frac{|1 - e^{-i\omega L}|^2}{|i\omega - L^{-1}(1 - e^{-i\omega L})|^2}
    \xrightarrow{\ \omega\to0\ } \frac{4\sigma_\xi^2(m)}{L^2\,\omega^2},
\label{eq:S_m_FIFO_pos}
\end{equation}
while the IID-SDE reference $dm_t=\sqrt{2D_{\mathrm{inst}}(m)}\,dW_t$ has $S_m^{\mathrm{IID}}=2\sigma_\xi^2/(L^2\omega^2)$. Inserting both into the Wiener--Khinchin integral of the main text, with $\int_0^\infty\omega^{-2}(1-\cos\omega T)\,d\omega=\pi T/2$ common to both, gives $R_{\mathrm{lin}}\to2$; numerical evaluation with the full spectrum~\eqref{eq:S_m_FIFO_pos} gives the crossover $R_{\mathrm{lin}}(T/L)<2$ plotted in Fig.~\ref{fig:wald_universality}(a) of the main text.

Table~\ref{tab:tau_extended} lists $\langle\tau\rangle/L^2$ at $m_0=1/2$ for the eight system sizes, and Table~\ref{tab:three_way} compares the FIFO urn with the IID-SDE reference driven by $D_{\mathrm{inst}}$, whose first passage time is $L^2\ln2$.

\begin{table}[tb]
    \caption{FIFO measurement of $\langle\tau\rangle/L^2$ at $m_0=1/2$, $n=10^6$ trajectories per $L$; errors are SEM. Deviation is from $\tfrac12\ln2=0.34657$.}
\label{tab:tau_extended}
\begin{ruledtabular}
\begin{tabular}{lcccccccc}
$L$ & 128 & 256 & 512 & 1024 & 2048 & 4096 & 8192 & 16384 \\
\colrule
$\langle\tau\rangle/L^2$ & $0.34886$ & $0.34721$ & $0.34755$ & $0.34689$ & $0.34666$ & $0.34687$ & $0.34657$ & $0.34695$ \\
$\pm$ & $0.00026$ & $0.00025$ & $0.00026$ & $0.00025$ & $0.00025$ & $0.00025$ & $0.00025$ & $0.00025$ \\
        Deviation & $+0.660\%$ & $+0.183\%$ & $+0.280\%$ & $+0.090\%$ & $+0.025\%$ & $+0.085\%$ & $-0.002\%$ & $+0.108\%$ \\
\end{tabular}
\end{ruledtabular}
\end{table}

\begin{table}[tb]
    \caption{Three-way comparison isolating the doubling, with $n=5\times10^4$ realizations for the SDE and $10^6$ for the FIFO urn. Errors are SEM.}
\label{tab:three_way}
\begin{ruledtabular}
\begin{tabular}{lccc}
        Method & $L = 128$ & $L = 256$ & $L = 512$ \\
\colrule
        Continuum SDE (IID, $D_{\mathrm{inst}}$) & $0.6950 \pm 0.0023$ & $0.6871 \pm 0.0023$ & $0.6891 \pm 0.0023$ \\
        BVP analytical & \multicolumn{3}{c}{$\ln 2 = 0.69315$ (all $L$)} \\
        FIFO discrete  & $0.34886 \pm 0.00026$ & $0.34721 \pm 0.00025$ & $0.34755 \pm 0.00026$ \\
\colrule
        Ratio FIFO / SDE & $0.5020$ & $0.5053$ & $0.5043$ \\
        Closed prediction / BVP & \multicolumn{3}{c}{$0.5$}
\end{tabular}
\end{ruledtabular}
\end{table}

The entropy profile $T_1(m_0)$ [Eq.~\eqref{eq:closed_tau}] was tested by direct simulation for $m_0\in\{1/8,2/8,\ldots,7/8\}$ and $L=128$--$16384$ [Fig.~\ref{fig:wald_universality}(b), main text]. The measured $\langle\tau\rangle/L^2$ follows the closed-form curve with a mean relative deviation below $0.5\%$ at every $L$, and weighted power-law fits $\langle\tau\rangle=A\,L^{\zeta}$ give $\zeta=2$ within $2\times10^{-3}$ at every $m_0$, with amplitudes within $1.5\%$ of the entropy form.

The second moment of Eq.~\eqref{eq:kimura_survival}, $T_2=2\sum_j c_j/\lambda_j^2$ with $c_j=P_{2j}(r)-P_{2j+2}(r)$ and $\lambda_j=2(2j+1)(2j+2)/L^2$, gives $T_1^2/(T_2-T_1^2)=1.858$ at $m_0=1/2$, reproduced by the FIFO data to $0.2\%$. An inverse Gaussian with this mean and variance approximates the $m_0=1/2$ density to within $3\%$ in total variation, but its tail rate $2.68/L^2$ differs from the exact $4/L^2$ and it fails for asymmetric starts such as $m_0=1/8$.

\section{Simulation details}
\label{sec:simulation}

Every run starts from a FIFO buffer holding $m_0L$ ones in uniformly random order and draws $X_t$ from Eq.~\eqref{eq:feedback}; under positive feedback it continues to absorption. Sample sizes are given in the captions. For Fig.~\ref{fig:negative_feedback}(b), $m_t$ is recorded after a burn-in of $50L$ steps and the autocorrelation is computed by FFT through the Wiener--Khinchin theorem. Three reference curves are not simulated. The Ehrenfest curves of Fig.~\ref{fig:negative_feedback} are the closed forms $\langle m_t\rangle-\tfrac12=(m_0-\tfrac12)(1-2/L)^t$ and $C(t')=(1-2/L)^{t'}$, and the reverse Ehrenfest curve in the inset of Fig.~\ref{fig:positive_feedback}(b) is the mean absorption time of the birth--death chain $n\to n\pm1$ with probabilities $n/L$ and $1-n/L$, obtained by solving $T_n=1+(n/L)\,T_{n+1}+(1-n/L)\,T_{n-1}$, $T_0=T_L=0$, directly; it follows $\langle\tau\rangle\simeq\tfrac14L\,[\ln(2L)+\gamma_E]$ to within $10^{-3}$ for $L\ge128$.

\end{document}